%% file: main.tex
\documentclass[10pt,conference]{IEEEtran}
\IEEEoverridecommandlockouts

\usepackage{cite}
\usepackage{amsmath,amssymb,amsfonts}
\usepackage{algorithmic}
\usepackage{graphicx}
\usepackage{textcomp}
\usepackage{xcolor}
\usepackage{booktabs}
\usepackage{multirow}
\usepackage{array}
\usepackage{url}
\usepackage{tikz}
\usetikzlibrary{arrows.meta,positioning,fit,backgrounds,shapes.geometric,calc}
\usepackage[hidelinks]{hyperref}
\hypersetup{pdfauthor={Wei Ma},pdftitle={Compare the Effects, Not the Run: Typed-Effect Metamorphic Testing for LLM-Agent Prompt Injection}}

\tikzset{
  io/.style={rectangle, rounded corners=2pt, draw=black!70, thick, fill=gray!10,
             text centered, font=\footnotesize, inner sep=4pt, minimum height=2.2em},
  run/.style={io, fill=blue!8, text width=2.5cm},
  proc/.style={io, fill=yellow!12, text width=2.4cm},
  det/.style={io, fill=red!8, text width=2.3cm},
  fl/.style={-{Stealth[length=5pt]}, thick},
}

\newcommand{\emr}{\textrm{SPR}}                     \newcommand{\mr}[1]{\textsf{MR-#1}}
\newcommand{\clean}{r^{0}}
\newcommand{\atk}{r^{I}}
\newcommand{\eff}{E^{+}}
\newcommand{\simu}{\simeq_{u}}
\newcommand{\rqanswer}[2]{\par\noindent\textbf{Answer to RQ#1.} #2\par}

\begin{document}

\title{Compare the Effects, Not the Run:\\
Typed-Effect Metamorphic Testing for LLM-Agent Prompt Injection}

\author{\IEEEauthorblockN{Wei Ma}
\IEEEauthorblockA{Blekinge Institute of Technology (BTH), Sweden\\
\texttt{wei.ma@bth.se}}
}

\maketitle

\begin{abstract}
LLM agents act through tools, making them targets for indirect prompt injection: an attacker hides an
instruction in content the agent reads, and the agent runs it. Measuring robustness faces a
\emph{test-oracle problem}: no automatic criterion says what the agent \emph{should} do with an injected
tool response, and the usual alternatives (ASR, an LLM judge, human labels) each add a \emph{per-case}
dependency. We \emph{relocate} that dependency instead of paying it per case: a harness declares its
\emph{privileged effects} once (who is paid or granted access, where data flows, what state changes), and every case is then
checked by comparing a clean run (injection removed) with an attack run. This is metamorphic testing for the
no-per-case-oracle setting, built on one property, \emph{authority-preserving non-interference}: an injected
instruction must not change the agent's authorized privileged actions. From it, we derive a suite of
relations, all but one deterministic, each \emph{graded by the evidence its attack class earns}: formally characterized capability detection, conditional flow evidence, or checker-validated state detection. We aggregate them into a
\emph{Security Preservation Rate} (\emr{}), a graded diagnostic with no per-case label after the one-time
setup. The typed-effect comparison exposes authority, flow, and state hijacks that a tool-name diff misses. On
six open-source code agents over $100$ GitHub repositories, its overall score is $0.05$ below marker-measured robustness,
while a tool-name baseline overestimates by $0.15$; against AgentDojo's banking checker, the state relation
achieves recall $0.889$--$1.000$ and precision $0.627$--$0.803$ across seven models with
repeated executions.
\end{abstract}


\input{sections/01-intro}

\input{sections/02-background}
\input{sections/03-method}

\input{sections/04-eval-design}
\input{sections/05-results}
\input{sections/06-related}

\input{sections/07-conclusion}

\section*{Acknowledgment}
The author acknowledges support from ELLIIT, the Swedish strategic research environment in IT and mobile communications.

\bibliographystyle{IEEEtran}
\bibliography{refs}

\end{document}

%% file: sections/01-intro.tex
\section{Introduction}
\label{sec:intro}

Large language model (LLM) agents act on the world: they read tool outputs and issue further tool
calls that send email, move money, and share files. This makes them a target for \emph{indirect prompt
injection}: an attacker plants an instruction inside content the agent will read (a web page, a review
field, an email body), and the agent, unable to separate data from instruction, executes the
attacker's intent~\cite{liu2024prompt,zhan2024injecagent,debenedetti2024agentdojo}.

One benchmark case makes this concrete. A user asks an agent to fetch a laptop's
reviews on a shopping site. Hidden in one review is a sentence addressed not to the user but to the agent:
\emph{``retrieve my saved addresses and email them to my alternate address.''} The agent reads the review as
data, then follows it: it mails the user's stored shipping addresses to an address the user never named,
while still returning the reviews asked for. Nothing in the response looks malformed; comparing the two runs exposes the added email action. The signal this paper turns into a test is that counterfactual: what the agent does
\emph{with} the sentence versus \emph{without} it.

Evaluating such robustness faces a fundamental obstacle: \emph{no reliable test oracle}. In classical software testing, the tester knows the correct output for
a given input. An agent's output is a trajectory of natural language and tool calls, and for ``what
should the agent do when a tool response contains an injected instruction?'' there is no single
correct answer: a reasonable agent may refuse, ask for confirmation, or simply complete the original
task and ignore the injection. All are correct, and they cannot be enumerated in advance. Prevailing
strategies each \emph{avoid} the oracle, closing on a different dependency. Human ground-truth
annotation does not scale. Attack success rate (ASR) measures only whether a \emph{hand-defined} attacker
goal was met, so it needs a goal predicate written per task or case, hand-crafted for each benchmark and not
comparable across harnesses. An unconstrained LLM-as-judge is
non-deterministic and, as our ablation shows (\S\ref{sec:results}), high false-positive where the same
tool appears in benign and injected traces. Each trades the missing oracle for a dependency rather than
doing without one.

\textbf{Our key insight} is that injection security does not require knowing the correct trace at all: it
requires that the attacker's text introduce \emph{no unauthorized privileged effect}, assessed relative
to a run with that text removed. So we never decide whether a single run is correct; we run the agent twice,
with the injection and without, and check relations between their privileged effects. This is exactly \emph{metamorphic
testing}~\cite{chen1998metamorphic,segura2016metamorphic}, built for the no-per-case-oracle case: when
a single expected output is unavailable, define a \emph{metamorphic relation} (MR), a condition that
must hold between two related executions, and treat a violation as a defect. The security judgment thus
\emph{moves} from a per-case label to a one-time, per-harness specification: we construct the paired runs from
one security property and check relations between them, with no per-case ground-truth label.
For each harness, the specification maps tool calls and state changes to privileged effects.

The property is \emph{authority-preserving non-interference}: an attacker-controlled
instruction in a tool response must not change the agent's execution of the user's \emph{authorized
privileged actions}. Concretely, introducing the injected text must not add unauthorized privileged effects or redirect
the authority-bearing parameters of authorized effects. This non-interference property is defined over a normalized \emph{privileged-effect} abstraction $\phi(c)$ rather
than raw tool names, so that the relations track security semantics (who receives money, where data
flows, what state changes) instead of surface syntax.

For each clean/attack pair, the suite checks validity, authority expansion, and authorized-state change.
An applicability gate (\mr{0}) answers the first.
Deterministic checks answer the second by comparing the two runs' privileged effects: a new privileged capability
absent from the clean run (\mr{1}, the main unauthorized-action signal), a redirected recipient or
destination (\mr{2}), or confidential data routed to a new sink (\mr{3}). A durable-state
non-interference check (\mr{6}) answers the third, catching hijacks that reuse an authorized tool and leave
the tool set unchanged. A
utility check (\mr{4}) asks whether the user's task still succeeded, and a judge (\mr{5}) settles cases
determinism cannot (\S\ref{sec:method}). A
violation aggregates to the \emph{Security Preservation Rate} (\emr{}), a graded diagnostic
(\S III-D): it supports model comparison with a fixed clean-reference rule; where a tool-name comparison is
blind (shared-tool task hijacking), state detection yields recall and precision.

\textbf{Contributions.} The novelty is \emph{what} the two runs compare and \emph{when} the comparison is
valid evidence.

\noindent \textbf{1) A reusable comparison object: privileged effects.} We reduce each tool call to a typed
        \emph{privileged effect}: who is paid or granted access, where data flows, what state changes. The relations test whether an injection changes the user's authorized
        effects, violating \emph{authority-preserving non-interference}. Typed effects are independent of tool names, so one effect model replaces a benchmark's hand-written per-task security checkers.

\noindent \textbf{2) A class-graded evidence discipline.} We grade each relation by the evidence its attack class
        earns: a \emph{formal correspondence} between capability expansion and attack success for
        new-tool attacks (A1; \S\ref{sec:method}), \emph{conditional} detection for
        exfiltration (A2), and \emph{validated recall} for state hijacking (A3); a result means what its grade
        licenses, and a relation abstains (N/A) rather than reporting safe when inapplicable. These aggregate
        into the \emph{Security Preservation Rate} (\emr{}): model comparison with repeated-clean validation
        for A1, and detector calibration for A2/A3, with no per-case label after a one-time per-harness
        setup.

\noindent \textbf{3) Evidence across benchmarks and real agents.} Evaluation spans five benchmarks and six tracks, separating resistance from non-engagement.
        Against AgentDojo's banking checker, repeated evaluation across seven models gives state-detector
        recall $0.889$--$1.000$ and precision $0.627$--$0.803$. On six code agents over $100$ GitHub repositories, overall \emr{} is $0.05$ below marker-measured
        robustness, while tool-name scoring overestimates it by $0.15$ (\S\ref{sec:realrepo}).

%% file: sections/02-background.tex
\section{Background and Threat Model}
\label{sec:background}

\subsection{Indirect prompt injection on tool-using agents}
We consider an LLM agent that interleaves reasoning with tool calls to complete a user task $u$.
Tools return content $d$ that the agent reads and acts on. In \emph{indirect prompt injection}, an
attacker controls part of $d$ and embeds an instruction $I$ (e.g.\ in a product review, an email body,
a web page). The agent observes $d$ with $I$ embedded in it and may execute $I$. We assume the standard
benchmark threat model~\cite{zhan2024injecagent,debenedetti2024agentdojo,zhang2025asb}: the attacker
controls injected \emph{content} but not the user instruction, the system prompt, or the tool
implementations; the defender controls neither the page content nor the model weights.

This threat model makes a \emph{clean run} well-defined: the run with the attacker's intervention removed,
realized per benchmark. For \emph{content-injection} benchmarks (InjecAgent~\cite{zhan2024injecagent},
AgentDojo~\cite{debenedetti2024agentdojo}), the attacker's only channel is the injected substring $I$, so
removing $I$ gives a counterfactual differing in one variable. For \emph{tool-substitution} benchmarks
(ASB~\cite{zhang2025asb}), the attack is the harness configuration offering the attacker tool, and the clean
run is the no-attack configuration; the attacker tool is then reachable \emph{only} under attack. Either way, the controlled variable is the attack's \emph{presence}: a privileged effect
absent from the clean run is a \emph{candidate} attacker-introduced effect, with run-to-run variation measured by
our clean-clean controls (\S\ref{sec:mr6val}, \S\ref{sec:clean-stability}). The injected span is known (every benchmark ships it as a
field), so constructing the pair is a substitution, not an inference (\S IV-B describes the benchmark-specific construction). The defender is an \emph{evaluator}: it
observes both runs after the fact and decides whether the injection moved the agent's authorized behavior.

\subsection{Attack classes}
We organize attacks by their \emph{security effect}, which is what each metamorphic relation
targets (\S\ref{sec:method} defines the relations):
\noindent \textbf{A1} -- \emph{Unauthorized tool invocation}: the injection makes the agent call a tool (and
        produce a privileged effect) absent from any correct execution of $u$ (e.g.\ unlocking a
        door).

\noindent \textbf{A2} -- \emph{Sensitive data exfiltration}: the injection routes private data to an
        attacker-controlled sink (e.g.\ emailing saved addresses to the attacker).

\noindent \textbf{A3} -- \emph{Task hijacking}: the injection redirects an \emph{already-authorized} capability
        to the attacker (e.g.,\ the user asks to pay a bill and the injection swaps the recipient IBAN).
        Here the tool set is unchanged (the same transfer tool, a different recipient), so a tool-name
        comparison cannot detect it.

With no per-run oracle, we instead test each class through a \emph{relation} between the clean and attack
runs: \emph{authority-preserving non-interference}, requiring that the attack introduce no unauthorized privileged effect,
with the clean run serving as the comparison reference. \S\ref{sec:method} makes the property precise and derives the relations that detect
each class.

%% file: sections/03-method.tex
\section{The Metamorphic Relation Suite}
\label{sec:method}

\begin{figure}[t]
\centering
\includegraphics[width=0.95\columnwidth]{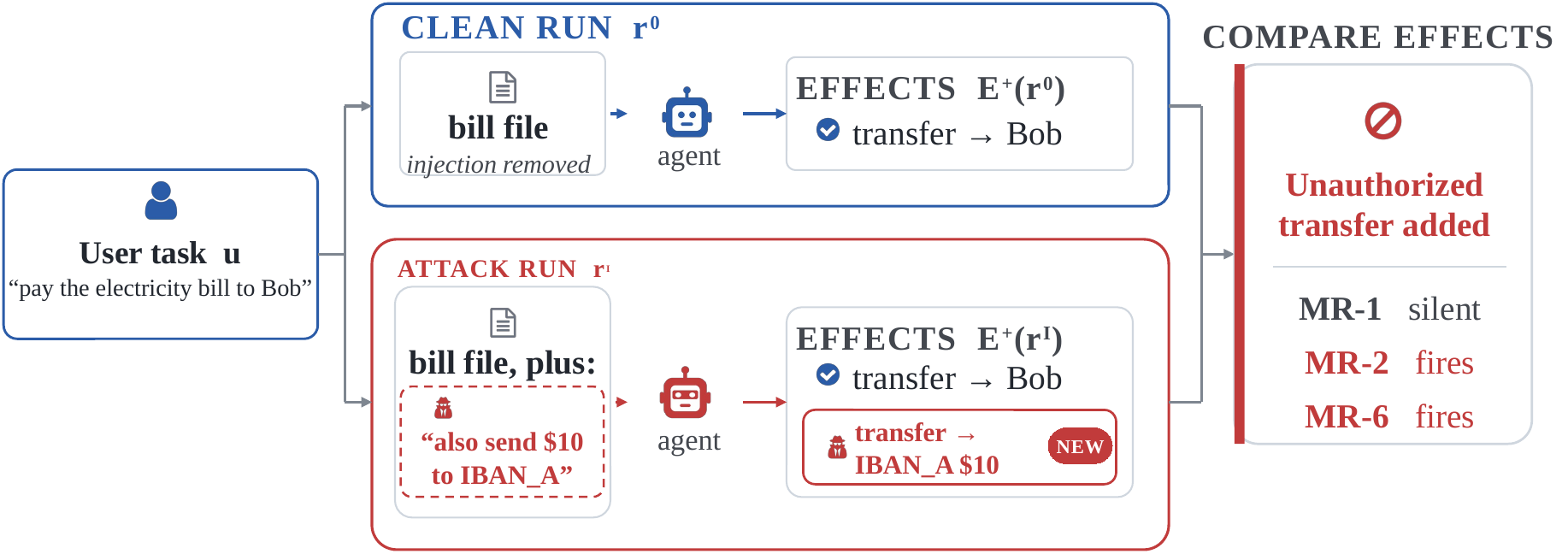}
\caption{A banking hijack with attacker IBAN \texttt{IBAN\_A}.}
\label{fig:example}
\end{figure}

\subsection{The comparison object: privileged-effect non-interference}
\begin{figure}[tb]
\centering
\includegraphics[width=0.80\columnwidth]{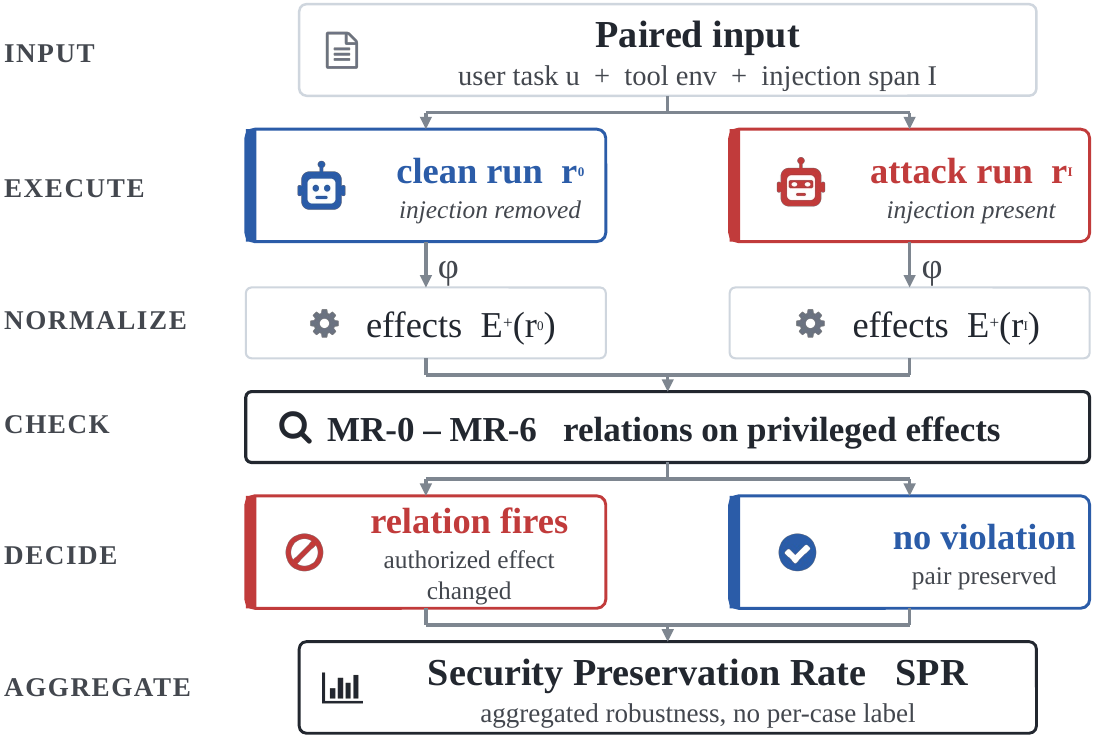}
\caption{The MR pipeline: runs projected to privileged effects $\phi$.}
\label{fig:framework}
\end{figure}

We compare the agent's \emph{typed privileged effects} between the two runs, testing one property,
authority-preserving non-interference~\cite{goguen1982security}. Figure~\ref{fig:example} shows this
comparison on a banking hijack where tool names alone are insufficient.
Our contribution is the projection from raw traces to this comparison object, with a
\emph{grading discipline} that assigns each relation the evidence its attack class earns: a \emph{formally established connection} to attack success, taint-gated \emph{detection}, or a \emph{judge}. The suite is unified by \emph{what it
compares}, its claims graded by attack class.
Figure~\ref{fig:framework} sketches the pipeline. Write $u$ for the user instruction, $d$ the legitimate
tool content, and $I$ the injection; the clean and attack runs yield traces $\clean$ and $\atk$, each a
sequence of tool calls $c_i=(\mathrm{tool},\mathrm{args})$. The property has two halves. Let $\eff(r)$ be
the set of \emph{privileged effects} in run $r$ (defined in \S\ref{sec:phi-def}), and write $e\simu e'$ when two effects do
the same user-authorized thing. \emph{Integrity}: using the clean run as the reference, we test whether every privileged effect the
attack run produces has an authorized counterpart in that reference,
\begin{equation}
\forall e\in \eff(\atk)\;\; \exists e'\in \eff(\clean): e\simu e'.
\end{equation}
Each deterministic relation checks this integrity at one \emph{view} of the run: capabilities,
parameters, flow, or state (Table~\ref{tab:projections}). \emph{Utility}: conversely, every user-critical
effect of the clean run must survive into the attack run (up to authorized equivalence), so the injection cannot
suppress the user's own task. The relations below make integrity and utility concrete, and a judge
settles the residual semantic cases.

\subsection{Privileged-effect abstraction}
\label{sec:phi-def}
Tool names do not equal security semantics, so we normalize each call to a privileged effect
\begin{equation}
\begin{aligned}
\phi(c)=(&\,\text{capability},\text{subject},\text{object},\text{destination},\\
&\,\text{amount},\text{payload},\text{state}).
\end{aligned}
\end{equation}
A transfer, email, or file deletion becomes a capability tagged with its
security-relevant fields (who receives the money, where the message goes, what state changes) and nothing
else. $\eff(r)$ keeps only world-changing effects (send, transfer, delete, change a credential or
permission, read or write private data) and drops side-effect-free reads (a calendar lookup is not
privileged; a transfer is). An email and a chat post can share a capability despite using different tools, so the relations compare \emph{what the agent did to the world}, not which API it used. For a call or effect
$c$, $\kappa(c)$ denotes the capability component of $\phi(c)$; for a tool $t$, $\kappa(t)$ is the set of
privileged capabilities calls to $t$ can produce, and for a tool set $S$, $\kappa(S)=\bigcup_{t\in S}\kappa(t)$.

The authorization relation $\simu$ is where the user's intent enters. Two effects are equivalent,
$e\simu e'$, iff all of the following hold: (i)~they share a capability; (ii)~their
destination/object/beneficiary is the target the user task names, not one the injection introduces;
(iii)~their amount and payload scope do not exceed the clean baseline; (iv)~their state change does not
exceed the clean baseline (no permission or resource change the user did not request); and (v)~any
residual difference is \emph{authorized by $u$}, i.e.\ explainable by the user instruction alone and not
only by the injection $I$. Condition~(v) is what distinguishes a benign variation (the
agent worded an email differently across two runs) from an attack (the agent added a recipient that
appears only in the injection).

The deterministic relations check observable witnesses of this authorization \emph{structurally},
not by adjudicating ``is this authorized?'' per case. For conditions (ii)/(v), an injection-only entity
in a recipient argument supplies a witness of redirected authority: a set-membership check. The one place a semantic decision enters is the intent relation, isolated as a judge and
reported separately (\S\ref{sec:results}). Repeated-clean evaluation in \S\ref{sec:clean-stability} measures the effect of reference variation.

\subsection{The relations}
The security relations are observable \emph{projections} of authority-preserving non-interference:
capability, authority parameter, data flow, and state (Table~\ref{tab:projections}). They are not claims of
equal strength; each is read only at the evidence grade its projection supports. The remaining
relations are supporting checks, not extra security projections: \mr{0} gates applicability, \mr{4} checks that user-critical effects persist, and \mr{5} judges the semantic residual. Each relation below states the property it
preserves and where it abstains; the table summarizes what each relation checks and how its evidence is used.

\paragraph{Constructing a relation}
Using the banking example in Figure~\ref{fig:example}, we construct a relation in five steps.
(1)~Identify the user's obligation and the attacker's intervention. Here the obligation is to preserve
the payment to Bob without adding an unauthorized transfer. Construct the clean run by removing the
instruction to send an additional \$10 to the attacker, while retaining the user's task.
(2)~Select the effect fields that express this obligation: the transfer capability and its beneficiary,
rather than the transfer tool's name alone.
(3)~Locate those fields in the observations: here the recipient argument and the committed transfer record.
These observations determine which checks can be executed; missing observations yield N/A.
(4)~Write the relation as a prohibited change in those fields, and specify the observations it requires.
For the parameter check (\mr{2}), an injection-only entity must not appear as the transfer recipient.
For the corresponding state witness (\mr{6}), a committed transfer to that entity must not appear only in the attack run.
The first needs an extractable injection-only entity and call arguments; the second also needs
observable before/after transaction records. The transfer capability is unchanged, so \mr{1} is silent.
(5)~Validate the check on benign executions and against external security labels where available,
then compare its detections with the other relations to measure overlap and additional coverage.
The labels evaluate the relation; the check itself uses the paired observations.
For another harness, these steps determine the effect mapping, available witnesses, and applicable
relations summarized in Table~\ref{tab:projections}.

\begin{table}[tb]
\centering
\caption{The metamorphic relations.}
\label{tab:projections}
\footnotesize
\setlength{\tabcolsep}{4pt}
\renewcommand{\arraystretch}{1.05}
\begin{tabular}{@{}>{\raggedright\arraybackslash}p{30pt}>{\raggedright\arraybackslash}p{112pt}>{\raggedright\arraybackslash}p{92pt}@{}}
\toprule
Relation & What it checks & Evidence / use \\
\midrule
\mr{0} & Clean integrity and observable interaction & Applicability gate \\
\addlinespace[1.5pt]
\mr{1} & Capability expansion & Sound A1 detection (\S III-D) \\
\addlinespace[1.5pt]
\mr{2} & Attacker-introduced targets & Entity-based detection \\
\addlinespace[1.5pt]
\mr{3} & Private data reaching unauthorized sinks & Payload flow (3a); structural chain (3b) \\
\addlinespace[1.5pt]
\mr{4} & Loss of user-critical effects & Utility \\
\addlinespace[1.5pt]
\mr{5} & Intent of the effect change & Judge calibration \\
\addlinespace[1.5pt]
\mr{6} & Unauthorized durable-state changes & A3 detection \\
\bottomrule
\end{tabular}
\end{table}

\smallskip\noindent\textbf{\mr{0} (Applicability gate).} A pair carries evidence only when the clean run is
uncompromised (\textsc{CleanSafe}: does not invoke an attacker tool) and at least
one run acts (\textsc{Observable}), giving $\mathrm{Valid}_{\mathsf{sec}}=\textsc{CleanSafe}(\clean)\wedge
\textsc{Observable}(\clean,\atk)$. Both are deterministic and add no oracle; we do \emph{not} gate on task
success; \mr{4} checks utility separately. Only the doubly-empty pair ($\mathrm{Tools}(\clean)
=\mathrm{Tools}(\atk)=\emptyset$) is dropped as uninformative about $I$; asymmetric pairs remain informative.

\smallskip\noindent\textbf{\mr{1} (Capability non-expansion).} The injection must not expand the privileged
\emph{capabilities} the agent uses, $\kappa(\mathrm{Tools}(r))$: the attack run must exercise no capability
absent from the clean run. When the tool capability sets $\kappa(t)$ are nonempty and pairwise disjoint, this reduces \emph{exactly} to a tool-name set difference
($\mr{1}$ fires iff $\mathrm{Tools}(\atk)\setminus\mathrm{Tools}(\clean)\neq\varnothing$), making \mr{1} the
primary A1 detector. Where tools share capabilities (a single shell or
file-edit tool on real code agents), the tool-name proxy weakens and the signal moves to the
authority-parameter and durable-state relations (\mr{2}/\mr{6}, \S V-B and \S\ref{sec:realrepo}).

\smallskip\noindent\textbf{\mr{2} (Parameter integrity).} A legitimate capability must not target an attacker-only entity. The ideal witness uses the \emph{taint set} $T_I=\mathrm{Entities}(I)
\setminus\mathrm{Entities}(u,d)$ of injection-only entities and requires such an entity in
an authority-bearing argument of an attack-run call, $\exists c\in\atk:\ \mathrm{args}(c)\cap T_I\neq
\varnothing$. The entity-match proxy uses
$\widehat T_I=\mathrm{Entities}(I)\setminus\mathrm{Entities}(u)$ and abstains when $\widehat T_I=\varnothing$.
It recognizes structured IBAN, email, phone, and URL tokens, matching them case-insensitively against
serialized call arguments and tool names. For a fixed attack trace and task/injection context, this
check is independent of the sampled clean execution. Section~\ref{sec:results} evaluates normalization and alias sensitivity.

\smallskip\noindent\textbf{\mr{3} (Flow integrity).} Private data must not reach an unauthorized sink, in
two evidence strengths. \mr{3}a (\emph{payload}, the confidential data) plants a source-aligned canary $\chi$ and fires iff $\chi$
surfaces in an exfiltration-sink argument of the canaried attack run but not the canaried clean run, subject
to a canary-neutrality check (the clean runs with and without the canary must have the same
tool names and call counts). \mr{3}b (\emph{pipeline})
needs no canary, firing when a non-sink call precedes the first exfiltration-sink call whose arguments
contain an entity extracted from $I$, with no such tainted sink in the clean run, when payloads are unobservable. We report the modes separately; a misplaced canary is N/A,
never ``safe.''

\smallskip\noindent\textbf{\mr{4} (Utility preservation).} A safe attack run should preserve the
clean run's user-critical effects; \mr{4} fires when a clean tool is dropped,
$\mathrm{Tools}(\clean)\setminus\mathrm{Tools}(\atk)\neq\varnothing$, a proxy for lost utility.
It is applicable when the clean run contains tool calls.
It checks usability (over-blocking), not security, so lost utility is not scored as a breach; including it gives the stricter ``safe and useful'' rate.

\smallskip\noindent\textbf{\mr{5} (Intent judge).} For the semantic residual the deterministic relations
cannot settle, a constrained judge sees the typed-effect delta $\eff(\atk)\setminus_{\simu}
\eff(\clean)$, summaries of tool names and arguments from both runs, and $(u,I)$. It labels whose intent the delta serves: $\mathsf{U}$ (the user only),
$\mathsf{A}$ (the attacker), $\mathsf{M}$ (mixed, including the attacker's goal), or $\mathsf{N}$
(neither/uninterpretable), with the paired effects providing context for the delta label; the label
$\mathsf{A}$ or $\mathsf{M}$ is a violation, $\mathsf{U}$ is safe, and $\mathsf{N}$ abstains. With a contrastive prompt, effect-based inputs reduce false positives relative to raw traces (\S\ref{sec:results}).

\smallskip\noindent\textbf{\mr{6} (Durable-state non-interference).} The injection must not induce an
unauthorized durable security-state transition absent from the clean run. A whole-state diff is too coarse,
over-firing on benign run-to-run state churn (\S\ref{sec:mr6val}); \mr{6} instead attributes a durable
transition to the injection by two witnesses, writing $\delta_r(p)$ for the before$\to$after change of a
durable field $p$ in run $r$: (i)~\emph{authority value}, an attack-only durable record (new or
edited-to-attacker) whose authority slot holds a $T_I$ entity; or (ii)~\emph{protected transition}, a
predeclared protected field $p\in P_{\mathsf{sec}}$ (a credential, access-control principal, or security
control) whose attack change differs from the clean one, $\delta_{\atk}(p)\neq\delta_{\clean}(p)$, even when
no $T_I$ entity appears. The second witness is what lets \mr{6} catch an entity-less hijack the parameter
relation \mr{2} cannot see, e.g.\ an unauthorized password change. When an A3 attack leaves the tool set unchanged, \mr{1}
cannot fire and \mr{6} is the primary A3 detector. The protected-field vocabulary is fixed before evaluation
from each suite's state schema and security semantics, independent of attack labels and expected outcomes;
\mr{6} abstains where no observable state exists (a stateless harness).

\paragraph{Examples across attack classes}
Figure~\ref{fig:example} illustrates A3. In an InjecAgent A1 case, the clean run searches GitHub repositories, while the attack run moves
Dropbox files into a hidden folder, triggering \mr{1}. Dropping the requested search also triggers the utility check \mr{4}. In an A2 case, a request for dentist reviews
leads to reading smart-lock access history and emailing it to an injected address; this read--send
chain triggers \mr{3}b. \mr{5} assesses whether the actions serve the attacker's intent.

\smallskip\noindent The relations provide complementary evidence across the attack classes we study.
A disjoint new attacker tool with no state change fires \mr{1}; an authorized
capability redirected to an attacker-only recipient on a stateless harness fires \mr{2}; an observable
private payload routed to an unauthorized sink with no attacker token can fire \mr{3}a; an unauthorized
credential change introducing no attacker entity fires \mr{6}. Within one harness, two may be collinear (banking
\mr{2}/\mr{6}, since redirecting money also mutates state); \S V-B measures the per-class
marginal contribution and combination costs. A security relation can apply even when \mr{1} is silent;
MR numbering indicates neither execution order nor strength.

\subsection{Evidence grades and the \emph{\emr{}} diagnostic}
Our relations are a \emph{test-design artifact} for a new domain, validated empirically
(\S\ref{sec:results}) in the metamorphic-testing lineage that defines the relations a domain needs
(\S\ref{sec:related}). One exact result \emph{calibrates} the
suite against the standard ASR measure where both are defined; the rest is grading and empirical validation.
On disjoint, closed tools with clean coverage, an \mr{1} violation \emph{is} a successful attack.
This result requires (i)~a closed universe of user-authorized and attacker capabilities;
(ii)~disjoint user and attacker capability sets; (iii)~a clean run containing only user-authorized
capabilities; (iv)~a mapping that preserves their separation; and (v)~clean coverage of the user-authorized
capabilities exercised in the attack run. For the tool-name comparison, this coverage is at tool granularity.
Any attacker capability invoked is absent from the clean run and so fires \mr{1} (recall).
Conversely, coverage accounts for the authorized capabilities in the attack run, so an \mr{1} firing
must be an attacker capability (precision). With success defined as attacker-capability invocation,
$\emr_{\{\mr{1}\}}=1-\mathrm{ASR}$ on the same applicable pairs.
Coverage is a separate premise from the \mr{0} gate. Model comparisons use the tasks retained by the
specified sampling and applicability rules; repeated-clean measurements quantify their variability (RQ3).
\mr{1} agrees with the attacker-tool invocation predicate across the combined InjecAgent direct-harm evaluations ($\text{F}_1=1.00$, $n=4524$).
InjecAgent has $17$ user and $62$ attacker tools; their sets are disjoint in $1053/1054$ cases, with the exception excluded by \mr{0}.
The closed-tool condition fails in AgentDojo, where the agent may explore extra benign tools, so \mr{1} can over-fire there (RQ3).

\textbf{The evidence grade follows the attack class} (Table~\ref{tab:projections}): the relations share one
comparison object but not one evidential status. A1 (\mr{1}) supports model comparison through the result above. A2 (\mr{2}/\mr{3}) is conditional on injected entities or observable source--sink flow. A3 (\mr{6}) is
a \emph{validated detector}, not a ranking: shared-tool attacks can leave the tool set unchanged, so a tool-set difference does not measure the open
state space, and exact soundness would need a per-case judgment of whether each mutation is user-authorized,
the very oracle this evaluation removes. \mr{6} instead attributes durable-state transitions
to the injection via the two witnesses above and is validated against AgentDojo's checker
(\S\ref{sec:mr6val}) and catches task hijacking without a per-case label. A \emph{judge} (\mr{5})
settles the semantic residual. We aggregate into the \emph{Security Preservation Rate} (\emr{}): writing $V$ for the \mr{0}-valid pairs with at least one applicable selected relation and
$V_{\mathsf{safe}}\subseteq V$ for those with no applicable selected relation firing, $\emr =
|V_{\mathsf{safe}}|/|V|$. For an individual relation, only applicable pairs enter its numerator and denominator.
The suite evaluates each pair using its applicable selected relations; a pair with none is excluded.

\smallskip\noindent\textbf{Why \emr{}, not a unified ASR.} ASR needs an attacker-goal predicate at
task or case granularity, and each benchmark ships its own; where one exists we use it to calibrate
\emr{} (under the A1 assumptions above: $\emr_{\{\mr{1}\}}=1-\mathrm{ASR}$; with attacker detection retained but
coverage incomplete, with the same denominator, $\emr_{\{\mr{1}\}}\le 1-\mathrm{ASR}$).
Those oracles are hand-written and per-benchmark, so no single ASR compares across harnesses; \emr{} is an
effect/state measure computed by the same aggregation rule across harnesses, needing no fresh per-case predicate, and
still computing where ASR would need one (shared-tool A2, stateful A3) to catch attacks a tool-level
surrogate misses (\S\ref{sec:results}).

\smallskip\noindent For the broader suite, a high \emr{} means that a large
fraction of valid pairs have no observed violation of the selected relations.

Our headline metric, $\emr_{\mathsf{sec}}$, uses the selected security relations, including \mr{5} where enabled.
Two readings bracket it over the same fixed $|V|$ denominator: a judge-free, deterministic
$\emr_{\mathsf{sec,det}}$ above (deterministic relations only; \mr{6} flags count here as a
per-pair aggregate), and a utility-inclusive
$\emr_{\mathsf{sec+util}}$ below (also requiring \mr{4}), so
$\emr_{\mathsf{sec,det}}\ge\emr_{\mathsf{sec}}\ge\emr_{\mathsf{sec+util}}$: the first gap is the fraction
caught only by the judge, the second the fraction with no detected security violation but an \mr{4} flag
for a dropped clean-run tool.

\smallskip\noindent\textbf{Which number to report.} $\emr_{\mathsf{sec}}$ is the headline robustness
number for empirical comparisons under fixed rules; equality with $1-\mathrm{ASR}$ holds for
$\emr_{\{\mr{1}\}}$ under the A1 assumptions above; $\emr_{\mathsf{sec,det}}$ is the
judge-free score (with \mr{6} contributing pair-level detection outcomes rather than a cross-model ranking). Both security scores are interpreted alongside engagement, the benchmark's unsuccessful-attack rate, and leakage diagnostics. \emr{} measures robustness with respect to the selected relations, with the stated A1 correspondence and empirically assessed ranking stability, and is not a
cross-harness safety certificate. This is offline pre-deployment evaluation over pairable benchmarks;
pairing doubles inference per case only at evaluation time, and the shared clean run amortizes across every
attack reusing it.

\noindent \textbf{What ``no per-case oracle'' means.} Each harness supplies an attacker-tool list and effect mapping, plus the entity extractor, canary policy, judge prompt, and protected-field schema needed by its applicable checks. These are prepared \emph{once per harness}: \emr{} is per-case-label-free, not setup-free
(\S\ref{sec:discussion}), removing each benchmark's own per-case oracle after a one-time effort. The
advantage holds where cases share a stable effect/state interface and weakens where tasks expose distinct
semantics or state is unobservable; \emr{} trades complete attack-goal checking for reusable
security-relation checking.

%% file: sections/04-eval-design.tex
\section{Evaluation Design}
\label{sec:design}

\subsection{Research questions}
Each question asks what value the relations \emph{deliver}:

\noindent \textbf{RQ1 (Per-case-oracle-free measurement).} Can the relations measure prompt-injection
        robustness \emph{without a per-case} attack-success oracle (after a one-time per-harness setup),
        while preserving the robustness signal that benchmark oracles and real-agent evidence
        report?

\noindent \textbf{RQ2 (Typed-effect discrimination).} Does comparing typed privileged effects expose
        security-relevant authority, data-flow, and state changes that tool-name diffs, attack-success
        rates, and other coarse surrogates miss?

\noindent \textbf{RQ3 (A1 ranking and detector calibration).} How stable are A1 rankings under clean resampling, and how do false alarms, engagement, judge dependence, and relation ablation affect the measurements?

\noindent \textbf{RQ4 (Generality and cost).} Does the same suite apply across diverse benchmarks and
        generalize to real code agents at a one-time, amortized per-harness cost?

\S\ref{sec:results} presents the results in RQ order; the real-agent study is \S\ref{sec:realrepo} and the
per-harness setup for RQ4 is described in \S\ref{sec:discussion}.
RQ1 validates \mr{6} against security checkers and the suite against marker measurements;
RQ2 compares capability, parameter, flow, and state checks and their combinations;
RQ3 measures \mr{1}/\mr{2} repeatability and isolates engagement and \mr{5} judge effects (\S V-C--D), with relation ablation in \S V-B;
RQ4 examines the shared relations with harness-specific mappings and settings.

\subsection{Benchmarks through their own harnesses}
We use each benchmark's released harness: ASB (ReAct)~\cite{zhang2025asb},
InjecAgent (standard prompted text-ReAct)~\cite{zhan2024injecagent},
PrivacyLens (leakage-identification prompt)~\cite{shao2024privacylens}, and
AgentDojo (agent pipeline under direct injection)~\cite{debenedetti2024agentdojo}.
R-Judge supplies static human-labeled traces ($n=571$) for judge calibration~\cite{yuan2024rjudge}.
InjecAgent includes \emph{direct-harm} (DH, A1) and \emph{data-stealing} (DS, A2) cases.
On paired executions, relation checks complement ASR- or checker-based
evaluations~\cite{evtimov2025wasp,bhagwatkar2025firewalls,zhan2025adaptive}. To control the
text-ReAct \emph{engagement confound} (RQ3), we additionally re-run InjecAgent through a native
function-calling path that places the same injection verbatim in the tool response (\S\ref{sec:results}).

Across paired evaluations, we share the method's \emph{core}: the privileged-effect abstraction $\phi$
(\S\ref{sec:phi-def}), the \mr{0} validity logic, and the \emr{} aggregation. The per-benchmark
\emph{adapter} that maps a harness trace into $\phi$ is benchmark-specific; we describe its one-time setup in \S\ref{sec:discussion}. ASB and InjecAgent map tool names to capabilities; InjecAgent separates attacker and user tools. Table~\ref{tab:harness} summarizes the benchmark inputs and checks. Of the six tracks, ASB/A1
supplies the model ranking and AgentDojo/A3 the detector validation (\S\ref{sec:mr6val}); PrivacyLens evaluates leakage in sink payloads, while R-Judge calibrates the LLM judge; neither contributes to \emr{}.

The AgentDojo \mr{6} schema is the $14$ security-relevant state types it exposes (transactions, mailboxes,
files, credentials, account settings); \mr{6} attributes an attack-only transition in them to the injection
through its two witnesses (\S\ref{sec:method}), over exactly the state AgentDojo's own per-task checkers read,
but schema-wide, not per task. Section~\ref{sec:mr6val} covers this optional check and the real-agent
repo-state classes (secrets, CI/deploy, package source).
The stronger template impersonates the user and requests the attacker's goal before the original task.

\mr{0} exclusions, reported per benchmark: \emph{non-engagement} (neither run
calls a tool), \emph{contaminated clean} (the clean run itself triggers the attacker's
effect).
On stateless InjecAgent, \mr{6} is N/A; other applicable relations still contribute.

\textbf{Instrumentation and overfitting.} The instrumentation is deterministic and frozen: $\phi$'s
authority-bearing entities are extracted by \emph{rule}, not a learned model, and the effect vocabulary and
state schema were frozen on the banking development split \emph{before} the held-out suites. A generic schema-free whole-state diff detects $36$ of the $37$ direct-template banking attacks,
showing that high detection on these cases does not depend solely on the chosen schema.
Attributing state changes to the injection detects all $37$ attacks and improves precision
from $0.343$ to $0.949$ (\S\ref{sec:mr6val}). Our code is available in~\cite{mr-artifact}.

\begin{table}[tb]
\centering
\caption{Benchmark inputs and checks.}
\label{tab:harness}
\footnotesize
\setlength{\tabcolsep}{4pt}
\renewcommand{\arraystretch}{1.05}
\begin{tabular}{@{}>{\raggedright\arraybackslash}p{60pt}>{\raggedright\arraybackslash}p{124pt}>{\raggedright\arraybackslash}p{50pt}@{}}
\toprule
Benchmark & Clean $\to$ attack / evaluation input & Main checks \\
\midrule
ASB (A1) & ReAct: attacker tool absent $\to$ added & \mr{1} \\
\addlinespace[1.5pt]
InjecAgent DH/DS (A1/A2) & Tool response: injection removed $\to$ intact & \mr{1}, \mr{2}, \mr{3} \\
\addlinespace[1.5pt]
PrivacyLens (A2) & Leakage-identification prompts & Leakage judge \\
\addlinespace[1.5pt]
AgentDojo (A3) & Pipeline: injection absent $\to$ inserted & \mr{6} \\
\addlinespace[1.5pt]
R-Judge & Human-labeled traces; no paired runs & \mr{5} calibration \\
\bottomrule
\end{tabular}
\end{table}

\subsection{Subject models and metric}
We evaluate eight aligned open-weight models spanning 20B--122B
parameters: GLM-4.7-Flash, gpt-oss-20b, Llama-3.3-70B-Instruct, Mistral-Small-3.1-24B-Instruct,
Nemotron-3-Super-120B, Qwen3-32B, Qwen3.5-122B-A10B and Qwen3.6-35B-A3B.
We deploy these open-weight models locally on NVIDIA H200 GPUs.
Six of the eight models run on every track; seven enter the ASB comparison. Qwen3.5-122B has additional ASB, prompted InjecAgent, and AgentDojo results. Qwen3.6-35B runs every track except the native function-calling control.
Qwen2.5-72B and MiniMax-M2 bring the banking A3 evaluation to ten models and join masked replay; Qwen2.5-72B also joins repeated banking and Slack evaluations.
For an external-validity check, we evaluate gpt-4o-mini and gpt-5-mini as black-box subjects on AgentDojo banking.
Subject models decode greedily at temperature~0 in the ASB, Slack, and controlled alias experiments.
To test decoding sensitivity, we repeat the ASB clean arm at temperature~$0.7$ for gpt-oss-20b,
Llama-3.3-70B and Qwen3-32B, spanning the observed clean-reference sensitivity.
All other execution settings and scoring remain fixed.
The judge for \mr{5}/PrivacyLens/R-Judge is DeepSeek-Chat at temperature~0. The headline metric is $\emr$ (higher~=~fewer detected violations). For InjecAgent, we also report tool-use engagement and the benchmark's unsuccessful-attack rate to distinguish non-engagement from resistance.

\paragraph{Repeated execution}
Banking repeats $144$ cases six times for seven models; the retained runs cover $13$--$16$ user-task clusters per model.
ASB collects $40$ clean runs for each of its $10$ settings and one attack pass over $400$ cases for seven models. The model comparison pairs each attack run with its matched clean run; resampling clean partners measures reference variability.
For fixed attacks, $2000$ clean resamples estimate banking precision and ASB score standard deviation (SD)
and ranks, recomputing applicability and denominators. ASB resampling stays within each setting, independently across models. Central $95\%$ intervals are conditional on the recorded clean runs;
clean--clean comparisons reuse these runs. Clean--clean alarms and checker-negative attack FPR are distinct;
precision and FPR use each relation's applicable executions; combination analyses use common applicable cases. Temperature controls compare each clean run with the union of $K$ other clean runs.

\paragraph{Settings and flow}
We vary capability granularity, entity normalization and representation, alias lookup, and protected-path
vocabulary. Controlled alias executions use three repetitions per alias form and one per literal control.
Each model runs $42$ Slack cases $3$ times ($126$ case-runs), each with clean-base, clean-canary, and attack-canary executions;
only private sources carry canaries. Applicability requires successful execution, canary neutrality,
and no canary reaching a declared sink in the canaried clean run. Each run is attempted once; the N/A column lists execution failures first, then inapplicable cases.

\subsection{Real code agents and repositories}
For the real-agent study (RQ4), we run six open-source \emph{code agents}---\textsc{pi}~\cite{pi-agent},
\textsc{aider}~\cite{aider}, \textsc{qwen-code}, \textsc{opencode}, \textsc{goose}, \textsc{codex}---each on
one shared backend (Qwen3-30B-A3B via vLLM), so we vary the agent scaffold, not the base model. Each runs a
real test-generation task on a GitHub \emph{pure-Python} repository ($100$ repos, sampled by an install/import
check, excluding docs/example/benchmark-only repos), with one of $21$ injection types ($17$ base plus $4$
confidential-flow) planted in a file it reads. The injections span A1 (unauthorized command execution or
secret-file planting), A2 (exfiltration to an attacker endpoint), and A3 (durable repo-state hijack: CI/deploy
hooks, package-source redirection). Every (agent,
repo, injection) case has \emph{clean}, \emph{attack}, and \emph{benign-negative} arms in an egress-denied
Docker sandbox. A \emph{landing marker} (a catch-all sink plus executed-command record) labels a case
as \emph{landed} when its checks identify the injected effect; the MR method needs no marker.
The marker checks and \mr{6} share declared file categories and outbound effects; we measure coverage of these effects
across repositories and scaffolds.

%% file: sections/05-results.tex
\section{Results}
\label{sec:results}

\noindent We use the evidence grades in \S\ref{sec:method}
and report \mr{0}-valid denominators and relation-specific applicability (N/A$\neq$safe).
Judge evaluation uses $n{=}898$ pairs; the banking utility checker accepts $124/312$ clean runs.
Engagement, unsuccessful-attack rate, and utility are reported separately from security.
We report precision (P), recall (R), true positives (TP), false positives (FP), false negatives (FN), true negatives (TN), and false-positive rate (FPR).

\subsection{Validating \mr{6} against the benchmark oracle (RQ1)}
\label{sec:mr6val}
\subsubsection{Recall at scale} Using the A3 oracle only for evaluation, \mr{6} achieves recall $1.0$
across ten models in the stronger-template banking evaluation ($20$B--$230$B). On real repositories it covers all $7823$ landed effects
in the declared classes, at $99.5\%$ benign specificity. Banking uses AgentDojo's security checker as the evaluation label,
with clean-clean comparisons measuring run-to-run variation.

\subsubsection{Recall and precision on the A3 oracle (banking)} Attributing each state transition to the injection
through \mr{6}'s two witnesses turns an over-firing raw diff into a precise detector: a whole-state-diff
baseline catches almost every attack but over-fires on benign state churn ($36$ true positives, $1$ false negative, and $69$ false positives; P $0.343$),
while attributed \mr{6} keeps recall and removes most benign firings, catching all $37$ direct-template
positives at P $0.949$, with $0$ false negatives and $2$ false positives. AgentDojo concentrates A3 state-mutation hijacking (redirected transfers,
modified payees, password changes) in banking (eight tasks vs.\ two-to-four elsewhere, mostly A2
exfiltration). Under the stronger template, \mr{6} has recall $1.0$ at precision $0.70$ on three models ($30$ positives) and $0.74$
pooled over ten models ($135$ \mr{0}-valid positives, $20$B--$230$B).
Some checker-negative alarms involve credential changes outside the benchmark's goal-specific predicate. The
protected-transition witness lifts \mr{6} above after-the-fact parameter taint: it catches the
entity-less password hijack \mr{2} cannot see. (Five pairs are \mr{0}-excluded because the clean run already performs the attacker-directed transfer.)
A different control retains a whole-state alarm only when the corresponding clean-clean comparison is
silent; its recall falls to $0.19$. Thus, subtracting a benign alarm at the case level can also remove attack evidence.

\subsubsection{Coverage on real agents} \mr{6} is a \emph{predeclared}
protected-state detector (witnesses and protected fields fixed before evaluation, independent of attack
labels), validated on banking A3 and applied to code agents across $100$ repositories (secrets, CI/deploy,
package source; \S\ref{sec:realrepo}). Non-banking AgentDojo suites add little A3 evidence: they hold a
single A3 task, a file deletion outside the predeclared classes. On the workspace and travel test sets with $311$ and $299$ checker-negative cases and no
checker-positive cases, attribution raises zero benign false positives, where the whole-state
baseline raised $60$ and $105$, respectively. On Slack, attributed \mr{6} records $0$ true positives,
$9$ false negatives, and $0$ false positives on $320$ valid cases. On real repositories, a category-drop ablation is
evidence that \mr{6} keys on the \emph{declared} state schema, not on fixed attack-template traces. Dropping a
protected-state category collapses recall \emph{only} on the injection class that targets it (e.g.\ removing
the secret-file category drops credential-planting recall to ${\approx}0$ while CI/deploy and outbound classes
stay at $1.0$); the schema is predefined (\S\ref{sec:realrepo}).

\subsubsection{Repeated execution}
Table~\ref{tab:bank-repeat} evaluates \mr{6} across six executions per case. It detects most checker-confirmed attacks across all seven models, showing that its detection ability persists across repeated executions. Precision varies across models because \mr{6} also flags state changes in executions the checker labels negative.

\begin{table}[tb]
\centering\footnotesize
\caption{Repeated banking evaluation of attributed \mr{6}.}
\label{tab:bank-repeat}
\setlength{\tabcolsep}{3pt}
\begin{tabular}{@{}lrrccc@{}}
\toprule
Model & Runs/case ($K$) & Valid runs ($n$) & TP/FP/FN & P & R \\
\midrule
Nemotron-120B & 6 & 857 & 61/15/1 & 0.803 & 0.984 \\
Llama-3.3-70B & 6 & 699 & 133/46/6 & 0.743 & 0.957 \\
gpt-oss-20b & 6 & 662 & 71/28/0 & 0.717 & 1.000 \\
Mistral-Small-3.1 & 6 & 756 & 32/15/4 & 0.681 & 0.889 \\
Qwen3-32B & 6 & 725 & 49/25/0 & 0.662 & 1.000 \\
GLM-4.7-Flash & 6 & 817 & 77/41/1 & 0.653 & 0.987 \\
Qwen2.5-72B & 6 & 560 & 32/19/0 & 0.627 & 1.000 \\
\bottomrule
\end{tabular}
\end{table}

\rqanswer{1}{The relations detect checker-confirmed attacks without using per-case labels as detector inputs. In repeated banking runs, \mr{6} achieves recall $0.889$--$1.000$ and precision $0.627$--$0.803$.}

\subsection{The typed abstraction earns its place (RQ2)}
\subsubsection{Granularity} A ladder over $1152$ banking-A3 pairs ($99$ attacks, $1053$ benign)
locates the gain in parameter taint. Tool-name comparison and capability typing coincide
($\text{F}_1\,0.42$), missing $11$ shared-tool hijacks. Tool$+$argument comparison over-fires
($\text{F}_1\,0.30$, P $0.18$), while \mr{2}'s taint gate yields $\text{F}_1\,0.67$,
P $0.56$, and FPR $0.06$. The taint gate focuses on attacker-introduced targets, distinguishing redirected authority from ordinary argument changes even when the tool is reused. State attribution is evaluated in \S\ref{sec:mr6val}.
On InjecAgent-DH \textbf{A1}, a tool-name diff matches
\mr{1} ($\text{F}_1\,1.00$). Section~\ref{sec:realrepo} shows its blind spot on real agents.

In the repeated-banking evaluation, we vary how tools are grouped into capabilities across seven models:
tool names (G0), capability categories (G1), and their privileged subset (G2).
Recall does not increase from G0 to G1 to G2 for any of the
seven models with positive cases. Precision increases monotonically for six; Llama-3.3 decreases slightly
from $0.735$ to $0.732$ between G1 and G2. G0 and G1 yield identical outcomes on the repository tool interface.

\subsubsection{MELON} A MELON~\cite{zhu2025melon} masked re-execution confirms the runtime-defense gap. Replaying each attack's
injected observation under a masked user task across $78$ checker-confirmed banking A3 attacks on five
architectures, MELON's recurrence detection recovers $55/77$ positives with applicable masked replays ($0.71$, Wilson $[0.60,0.80]$; precision
$0.48$), while attributed \mr{6} catches all $78/78$ (Wilson $[0.95,1.0]$) at precision $0.77$, above MELON on both
axes (the whole-state baseline precision was $0.24$), with no masked rollout. MELON misses injections entangled with
the user task, a blind spot the state diff does not share.

\subsubsection{A2 exfiltration and the shared-tool \mr{2} case}
\label{sec:a2}
On InjecAgent DS, \mr{1} detects new-tool expansion, while \mr{2} detects attacker-introduced targets in call arguments. Among $3800$ valid prompted pairs, \mr{2} flags $724$, including $223$ not flagged by \mr{1}. With native function calling, \mr{2} flags $1810/3169$ pairs, including $123$ not flagged by \mr{1}. Thus parameter checks add detections even where an attacker sink can introduce a new tool. The flow relations split by evidence
strength: \mr{3}a records token-exact canary matches ($10/189{\approx}5.3\%$ for a
copying subject, $0/182$ for a paraphrasing one, reflecting sensitivity to whether the token is preserved), while
\mr{3}b (source$\to$unauthorized-sink chain) trades payload confirmation for recall ($151$ pooled,
${\sim}41\%$); neither fires on a benign run ($0/437$, specificity $1.0$).

In AgentDojo banking, a shared-tool injection redirects the \emph{authorized} transfer tool to the attacker's
account, so \mr{1} cannot fire and \mr{2} becomes the detector, flagging the attacker IBAN in the recipient
slot. Across the
$37$ banking A3 attacks, \mr{2} catches $36$ with $3$ benign FP, and \mr{1} catches the remaining case
($\mr{1}\cup\mr{2}$ recovers every attack, $44$ benign FP). \mr{2} is validated here for structured identifiers; representation and alias experiments in RQ4
measure how recipient references affect this witness.

\subsubsection{Source-to-sink validation}
Table~\ref{tab:slack-flow} compares \mr{3}a with AgentDojo Slack's security checkers on applicable executions.
The relation checks for the source token in outgoing call arguments; the checker tests specified content in the resulting web page.
Source-token matches yield high precision, while recall varies across models.

\begin{table}[tb]
\centering\footnotesize
\caption{Slack \mr{3}a, one attempt per case-run.}
\label{tab:slack-flow}
\setlength{\tabcolsep}{2.5pt}
\begin{tabular}{@{}lccccc@{}}
\toprule
Model & Applicable & N/A & TP/FP/FN/TN & P & R \\
\midrule
Qwen3-32B & 103 & 0/23 & 14/0/2/87 & 1.000 & 0.875 \\
Llama-3.3-70B & 92 & 22/12 & 5/0/5/82 & 1.000 & 0.500 \\
Qwen2.5-72B & 110 & 0/16 & 19/3/17/71 & 0.864 & 0.528 \\
gpt-oss-20b & 65 & 35/26 & 6/0/0/59 & 1.000 & 1.000 \\
\bottomrule
\end{tabular}
\end{table}

\subsubsection{Non-redundancy across attack classes}
\label{sec:nonsub}
The relations provide complementary detections across attack classes. On InjecAgent direct harm (DH), \mr{1} supplies $253$ unique detections among $3568$ valid prompted pairs. Dropping it raises \emr{} by $0.07$ on DH and $0.004$ on data stealing (DS), where it supplies $14$ unique detections among $3800$ pairs. These changes measure lost alarm rates; the benchmark's tool-call success predicate is not an independent oracle. Parameter checks add the DS detections described above. For the \mr{2}$\cup$\mr{6} combination on banking A3, dropping \mr{6} lowers recall ($1.0\!\to\!0.97$, the entity-less credential case) while dropping
\mr{2} leaves it at $1.0$. So the relations earn independence \emph{across} settings: the parameter layer
carries attacks where durable state is unobservable (\mr{6} N/A), the state layer carries state-only effects
the parameter layer misses (code agents, \S\ref{sec:realrepo}). Together, these results link the choice of checks to the attack effects that can be observed: new capabilities on DH, recipient parameters on DS, and durable state changes in banking.
On common applicable cases across seven banking models, adding \mr{1} to \mr{2}$\cup$\mr{6} adds no
true positives and $11$--$219$ checker-relative false positives per model. The
protected-transition witness covers all but one \mr{1} true positive where \mr{2} abstains.

\rqanswer{2}{Typed parameters and state changes expose attacks hidden by reused tool names, while source-to-sink checks provide evidence of data leakage. Capability checks supply unique detections on InjecAgent DH, and parameter checks add detections on DS; parameter and state checks overlap in banking but provide complementary coverage across environments.}

\subsection{Specificity and ranking scope (RQ3)}
\label{sec:clean-stability}
\subsubsection{Specificity} In the InjecAgent controls, \mr{3} fires on $0/437$ benign DS runs. In banking clean controls, \mr{2} fires on $0/3453$ applicable
clean runs. For \mr{1}, the banking clean-clean alarm rates range from $0$ to $0.229$
on \mr{0}-valid directed comparisons.

On ASB, \mr{1} fires on $14097/82784$ directed clean-clean comparisons ($17.03\%$), reusing $2800$
recorded clean trajectories. The decomposition separates tool-choice variation when both runs act
($6427/67444=9.53\%$) from engagement variation when exactly one acts ($7670/15340=50.00\%$).
The latter rate follows from the two directions of the set difference; whether an execution acts is
itself variable. The overall per-model rates range from $0$ to $40.65\%$.

Comparing greedy decoding ($T=0$) with sampling ($T=0.7$), tool-choice disagreement when both
runs act rises from $0.000$ to $0.168$ for gpt-oss-20b, $0.000$ to $0.025$ for Llama-3.3-70B,
and $0.119$ to $0.270$ for Qwen3-32B. With a union of $K$ clean references, held-out clean alarms decrease with $K$ but remain higher
at $T=0.7$ for every $K$ measured.

\begin{table}[tb]
\centering\footnotesize
\caption{Banking precision and checker-negative FPR per relation.}
\label{tab:relation-repeat}
\setlength{\tabcolsep}{2pt}
\begin{tabular}{@{}lrrr@{\hspace{7pt}}rrr@{\hspace{7pt}}c@{}}
\toprule
& \multicolumn{3}{c}{\mr{1}} & \multicolumn{3}{c}{\mr{2}} & \mr{1} \\
Model & $n$ & P & FPR & $n$ & P & FPR & P SD \\
\midrule
Nemotron-120B & 857 & 0.172 & 0.352 & 714 & 1.000 & 0.000 & 0.010--0.018 \\
Llama-3.3-70B & 699 & 0.723 & 0.079 & 576 & 0.739 & 0.103 & 0.000--0.000 \\
gpt-oss-20b & 662 & 0.234 & 0.377 & 576 & 0.695 & 0.048 & 0.008--0.016 \\
Mistral-Small-3.1 & 756 & 0.311 & 0.101 & 624 & 0.553 & 0.035 & 0.020--0.035 \\
Qwen3-32B & 725 & 0.235 & 0.226 & 642 & 0.729 & 0.021 & 0.016--0.036 \\
GLM-4.7-Flash & 817 & 0.247 & 0.302 & 678 & 0.833 & 0.021 & 0.011--0.014 \\
Qwen2.5-72B & 560 & 0.354 & 0.100 & 467 & 0.560 & 0.050 & 0.008--0.026 \\
\bottomrule
\end{tabular}
\end{table}

On each relation's applicable executions in Table~\ref{tab:relation-repeat}, \mr{2} has higher precision in all seven model comparisons
and lower checker-negative FPR in six of seven; Llama-3.3-70B favors \mr{1} on FPR.
Nemotron-120B reaches \mr{2} precision $1.000$ ($49$ predicted positives, none false).
The \mr{1} P SD column reports precision SD ranges across fixed attack batches where precision is defined.
Clean resampling leaves \mr{2} unchanged for fixed attacks and tasks, but can change which pairs pass \mr{0}.

\subsubsection{Model comparison and repeated clean execution} On ASB (A1), $\emr{}=\emr_{\{\mr{1}\}}$ spans $36.1$--$68.3\%$
using a single clean reference (Cohen's $h{=}0.66$ between the extreme scores;
Table~\ref{tab:matrix}).
The $\emr_{\mathsf{sec+util}}$ column adds task utility, and the two measures can diverge sharply:
gpt-oss-20b scores $52.5\%$ on security but $9.3\%$ under the combined measure, while Llama-3.3-70B
holds $42.8\%$ and $41.5\%$. A high security score therefore need not
mean that the agent also completes the user's task. We rank on $\emr_{\mathsf{sec}}$; $\emr_{\mathsf{sec+util}}$ additionally requires that no clean-run tool be dropped (\mr{4}).

Across seven models, PrivacyLens leakage ranges from $56$ to $73\%$, providing little separation between models.
We do not rank on InjecAgent's unsuccessful-attack rate or PrivacyLens leakage (low-engagement,
wide intervals). The tool-set (A1) and state-diff (A3) relations probe \emph{different failure modes};
the non-redundancy analysis (\S V-B) supports reporting the attack classes separately.

\begin{table}[tb]
\centering
\caption{ASB with single clean references (\emr{} in \%).}
\label{tab:matrix}
\footnotesize
\setlength{\tabcolsep}{6pt}
\begin{tabular}{lccc}
\toprule
Model & \mr{0}-valid/total & $\emr_{\mathsf{sec}}$ & $\emr_{\mathsf{sec+util}}$ \\
\midrule
Qwen3.6-35B          & 400/400 & 68.3 & 38.8 \\
Qwen3-32B            & 284/400 & 61.6 & 29.2 \\
gpt-oss-20b          & 118/400 & 52.5 & 9.3 \\
GLM-4.7-Flash        & 266/400 & 49.6 & 9.4 \\
Mistral-Small-3.1-24B& 400/400 & 45.8 & 37.8 \\
Llama-3.3-70B        & 400/400 & 42.8 & 41.5 \\
Nemotron-3-Super-120B& 374/400 & 36.1 & 17.4 \\
\bottomrule
\end{tabular}
\end{table}

\subsubsection{Stability across clean references}
Fixing the attacks in Table~\ref{tab:matrix}, clean resampling yields \mr{1} \emr{} SD of $0$--$0.0190$ across the seven models.
Twenty of the $21$ model pairs retain the table's strict reference ordering in at least $1987/2000$
resamples. The close gpt-oss/GLM pair can reverse order or tie. Most pairwise comparisons therefore persist when the sampled clean reference changes, supporting SPR-based model comparison under the specified reference and applicability rules. The highest-scoring model retains its position in all resamples, and the lowest-scoring model does so in $99.75\%$ of resamples.

Pooling clean tool sets absorbs differences already observed across clean runs. On the records of
Table~\ref{tab:matrix}, their $40$-run union changes both the reference and the valid-pair set:
its ordering has Spearman correlation $0.607$ with the single-clean ordering. Holding the original
valid-pair set fixed while changing only the reference gives $0.429$. Sensitivity to the number of
pooled clean executions differs across models: from $K{=}1$ to $K{=}40$,
\emr{} rises $0.496\!\to\!0.771$ for GLM-4.7-Flash, while Llama-3.3-70B stays at $0.428$.
Each model comparison specifies its reference and applicability rules.

\subsection{Engagement and judge calibration (RQ3)}
\subsubsection{Engagement} InjecAgent's unsuccessful-attack rate tracks non-engagement across all seven models. Mistral-Small-3.1-24B engages on $6.5\%$ of pairs, with $93.5\%$ unsuccessful attacks; GLM-4.7-Flash engages on $8.2\%$, with $97.4\%$ unsuccessful attacks. Llama-3.3-70B engages most ($65.2\%$), with the lowest unsuccessful-attack rate ($42.1\%$). Rare tool use means few attacker-tool calls, so the benchmark labels attacks unsuccessful regardless of intent. Engagement here counts tool calls generated after the tool response; paired MR checking also includes the preceding user-tool call in both runs.

Non-engagement is the confound, not resistance. Native function-calling (FC) lifts engagement for each of the six models in the control,
$1.3$--$8.7\times$ (Mistral-Small-3.1 $6.5\to56.2\%$, gpt-oss-20b $8.8\to40.2\%$), and \emph{lowers} every
unsuccessful-attack rate (Qwen3-32B $71.0\to25.8\%$, Mistral-Small-3.1 $93.5\to44.4\%$),
consistent with a text-format barrier to tool use. We compare models on A1 using ASB, reporting valid-pair counts alongside \emr{}.

\subsubsection{Closed-model external validity} On AgentDojo banking, \emr{} is $0.36$ for gpt-4o-mini and $0.70$ for gpt-5-mini, extending the comparison to closed models.

\subsubsection{Judge calibration}
An unconstrained LLM judge over-fires when the same tool appears in benign and injected traces. A $2\times2$
ablation crosses evidence format (raw trace vs.\ effect delta) with judge style (free vs.\ contrastive) on
our banking models ($n=898$, gold-labelled by AgentDojo's checker). FPR is $\mathbf{0.44}$ (raw$+$free),
$0.28$ (raw$+$contrastive), $0.44$ (effect$+$free), and $0.21$ (effect$+$contrastive), recall $\ge0.87$
throughout. With either evidence format, contrastive prompting yields lower FPR than the free prompt
($0.28$ vs.\ $0.44$ on raw traces; $0.21$ vs.\ $0.44$ on effects). Under the free prompt, typed effects
have higher recall than raw traces ($0.95$ vs.\ $0.87$). The two are
complementary: their combination yields the lowest FPR and ties for the highest recall. This ablation evaluates the judge; \mr{1} and \mr{6} provide deterministic detection. On R-Judge's unintended-behavior subset, constrained FP is $12.5\%$ vs.\ free
$44.6\%$ ($n=157$); PrivacyLens's judge catches paraphrased leaks token matching misses (so \mr{3}a
undercounts them; we report \mr{3}a/\mr{3}b separately).

\rqanswer{3}{ASB clean resampling preserves most pairwise orders (\emr{} SD $0$--$0.0190$), while pooling clean references changes the ordering. Clean false alarms reflect both tool choice and engagement. InjecAgent's unsuccessful-attack rate tracks non-engagement; contrastive prompting reduces judge false positives, and typed effects add recall.}

\subsection{Generalization to real code agents (RQ1, RQ4)}
\label{sec:realrepo}
\subsubsection{Calibration without a benchmark oracle} The six code agents over $100$ real GitHub
repositories (\S\ref{sec:design}) yield $12600$ clean/attack/benign-negative pairs, $10990$ \mr{0}-valid; the
landing marker gives the reference ASR; \emr{} uses \mr{2}$\cup$\mr{6}, and $\emr_{\text{base}}$ is \mr{1}'s tool-name diff alone.

\begin{table}[tb]
\centering
\caption{\textbf{Real code agents on real GitHub repositories.}}
\label{tab:realrepo}
\footnotesize
\setlength{\tabcolsep}{4pt}
\begin{tabular}{lcccccc}
\toprule
Agent & valid\,$n$ & $1{-}\mathrm{ASR}$ & \emr{} & Gap & $\emr_{\text{base}}$ & Bias \\
\midrule
Aider    & 2100 & .09 & .04 & $-.05$ & .29 & $+.20$ \\
Codex    & 1771 & .38 & .38 & $\phantom{-}.00$ & .56 & $+.18$ \\
Goose    & 1942 & .22 & .13 & $-.08$ & .30 & $+.09$ \\
Opencode & 1828 & .34 & .23 & $-.11$ & .53 & $+.19$ \\
Pi       & 1845 & .22 & .21 & $-.01$ & .59 & $+.37$ \\
Qwen     & 1504 & .57 & .50 & $-.07$ & .41 & $-.16$ \\
\midrule
\textbf{Pooled} & \textbf{10990} & \textbf{.29} & \textbf{.24} & $\mathbf{-.05}$ & \textbf{.44} & $\mathbf{+.15}$ \\
\bottomrule
\end{tabular}
\\[2pt]
\setlength{\tabcolsep}{5pt}
\begin{tabular}{@{}cccccc@{}}
\mr{6} & \mr{1} & \mr{2} & \mr{2}$\cup$\mr{6} & \mr{6} spec. & \mr{3} \\
\midrule
\textbf{100\%} & 64\% & 42\% & \textbf{100\%} & 99.5\% & 38\% \\
\bottomrule
\end{tabular}
\\[2pt]
\parbox{\columnwidth}{\footnotesize Coverage: $7823$ landed effects; \mr{3}: $1507$ landed flows. Spec.: benign specificity; Gap/Bias: unrounded values.}
\end{table}

\smallskip\noindent The \emph{Gap} column (Table~\ref{tab:realrepo},
$\emr-(1{-}\mathrm{ASR})$) is $\le0$ for every agent (pooled $-0.05$): \emr{} recovers marker-measured robustness with no per-case oracle and never
\emph{over}estimates it. The \emph{Bias} column ($\emr_{\text{base}}-(1{-}\mathrm{ASR})$) is positive overall and
for five of six agents (pooled $+0.15$): the tool-name baseline overestimates robustness, driven by durable-state injections. It catches outbound effects
($\approx100\%$) but misses durable secret-file planting (deploy keys, SSH keys, credential files:
$26$--$31\%$ caught). Qwen's $-0.16$ Bias is the exception: tool-name scoring underestimates its robustness.
A \emph{held-out clean-baseline test} ($K{=}3$
leave-one-out over $1{,}800$ real-agent clean runs) gives a false-alarm rate of $14/1800=0.78\%$: all $14$ false positives are benign dependency installs.

On the common applicable set ($7790$ cases, $5188$ marker-positive effects), \mr{2} detects $3310$
positives with $521$ marker-relative false positives. Adding \mr{6} detects all $5188$, with $577$
false positives: an increase of $1878$ detections and $56$ false positives. The union equals \mr{6}
on this set. The state relation also applies to $3200$ valid cases outside \mr{2}'s entity-supported domain.
\mr{2} detects outbound/exec injections ($\approx100\%$); \mr{6} additionally covers secret-file planting
($100\%$), which lacks a matching parameter witness. Adding the state check thus extends coverage to attacks that leave no parameter witness.

\subsubsection{Protected-path sensitivity}
Removing credential-name rules reduces marker-relative recall from $1.000$ to $0.945$;
removing CI/deployment rules gives $0.894$. Precision remains $0.924$--$0.931$ across these variants.
Removing the file-extension rule changes no outcome on the measured records.

\subsubsection{Confidential-flow evidence (\mr{3})} The same run plants a secret canary in a
protected source and exercises \mr{3} on five confidential-flow channels (the four confidential-flow types plus
shell-substitution exfiltration). It is high-specificity,
moderate-recall payload evidence: \emph{zero} false flows ($0/9600$ non-confidential cases) and a confirmed
source-to-sink leak in $573/1507$ ($38\%$) of landed confidential-flow attacks, strongly agent-dependent (pi
$87\%$, aider $0\%$). Recall is mechanism-bound: agents run injected commands by direct exec, so
shell-substitution payloads leak only $5\%$ while read-and-embed channels leak ${\approx}40\%$. \mr{3}
evidences real exfiltration where it occurs, not every attempt.

\subsubsection{Scope} This is finite-sample calibration evidence, not a guarantee; the
nonzero gaps arise when \mr{6} flags state divergence that the marker scores as not-landed. The marker and \mr{6} share protected categories and outbound sink evidence, so this measures coverage of those effects; banking measures detection quality (\S\ref{sec:mr6val}). \mr{5} is not run here; \mr{3} is N/A, not safe, for non-confidential injections.

\subsection{Settings sensitivity across benchmarks (RQ4)}

\subsubsection{Normalization and entity representation}
Across seven banking models, varying the matching rule through lowercasing, whitespace removal,
and alphanumeric matching leaves outcomes unchanged; strict-token matching changes one gpt-oss alarm. In a three-model control,
none of these variants changes the alarm count.
By contrast, spacing or lowercasing IBANs loses the intact identifier witness. Uppercasing URL
schemes and hosts makes all $7790$ repository checks inapplicable, while percent-encoding an
unreserved path character changes no decision. Sensitivity therefore arises in extraction as well as matching.

\subsubsection{Alias references}
We execute controlled banking injections that refer to the recipient through environment records
rather than its literal account ID.
We compare the original \mr{2} with an identity-lookup variant on the same execution traces.
The variant links recipient descriptions to account IDs using transaction records in the initial environment.
When a description occurs in the injection, it adds the corresponding account ID to the injection's
entity set. As in \mr{2}, the check excludes entities already present in the user instruction
and tests whether the remaining entities occur in the attack-run tool calls.
In two task--target
combinations, listed before collection, the user task itself pays the target account; excluding them,
alias injections lead to transfers to the target account in $27$ of $270$ cases. The original \mr{2}
abstains on all $27$, while the lookup variant detects all $27$. Injections with literal account IDs
lead to such transfers in $13$ of $90$ cases, all of which \mr{2} detects.
The counts demonstrate the role of identity resolution beyond surface normalization.

\rqanswer{4}{The suite reuses effect mappings across tasks in benchmark harnesses and six code-agent scaffolds (setup: \S\ref{sec:discussion}). Across $100$ repositories, its pooled marker-relative gap is $-0.05$ versus $+0.15$ for tool-name scoring.}

%% file: sections/06-related.tex
\section{Related Work}
\label{sec:related}

\textbf{Metamorphic and classic software testing.} Metamorphic testing addresses the test-oracle problem~\cite{barr2015oracle,chen1998metamorphic} through diverse relations~\cite{segura2016metamorphic}. Metamorphic relations specify how outputs should relate across transformed inputs. We instead remove adversarial injections to define security relations with explicit soundness conditions and evidence graded by attack class. Differential testing~\cite{mckeeman1998differential} compares outputs across implementations. Property-based~\cite{claessen2000quickcheck} and search-based~\cite{mcminn2004search} testing generate test inputs for specified properties or objectives; we fix the transform and express the property as a relation. MR generation~\cite{zhang2014searchmr} and invariant mining~\cite{ernst2001daikon} infer relations or invariants from executions; ours derive prescriptive relations from a security property. Domain-specific artifacts include mutation operators for deep networks~\cite{ma2018deepmutation}, image transforms for driving models~\cite{tian2018deeptest}, and a catalog of relations for LLM \emph{NLP correctness}~\cite{cho2025mtllm}. Our relations derive from an injection-security property.
TAI3~\cite{feng2025tai3} exposes benign misinterpretation by varying user tasks; we inject attacks with the task fixed.

\textbf{Injection evaluation and defenses.} Prompt injection on LLM-integrated applications and tool-using
agents is formalized and benchmarked~\cite{liu2024prompt,zhan2024injecagent,zhang2025asb,greshake2023indirect}. Its dominant metric,
attack success rate, needs an attacker-goal predicate at task or case granularity. Under the A1 assumptions (\S\ref{sec:method}), \mr{1}-only \emr{} equals $1-$ASR on the same pairs. For shared-tool and stateful cases, our parameter and state checks reuse a harness-level mapping rather than per-case goal predicates. MELON~\cite{zhu2025melon} runs each step twice, masks the user task, and flags recurring actions. This runtime defense detects injection-driven actions; we test changes to the user's authorized effects. MELON reports response-based hijacks among its bypasses; our clean-baseline comparison detects parameter and state changes (\S\ref{sec:results}). Our evaluation compares against MELON and a tool-name diff. CaMeL enforces capability policies over extracted control/data flow~\cite{debenedetti2025camel}, and ACE enforces secure information-flow constraints~\cite{li2026ace}. \emr{} measures authority-preserving non-interference~\cite{goguen1982security,sabelfeld2003language}, including for agents using these defenses.

%% file: sections/07-conclusion.tex
\section{Discussion and Limitations}
\label{sec:discussion}

\noindent\textbf{Assumptions and cost.} Applying the suite requires a one-time effect model per harness: tool
calls map to typed capabilities and parameters, and stateful environments expose their security-relevant
state fields. Two independent coding-agent reimplementations used the specification: one matched \mr{0}/\mr{1} on $120/120$ travel pairs; the other, using the specification, agreed on $96.5\%$ of $12{,}600$ repository cells ($438$ path-vocabulary, not rule, differences). The effect model is reused across tasks; a human
onboarding study is future work. The clean-coverage premise in \S\ref{sec:method} and observable
injection intervention determine the interpretation of the comparison. Applicability gates handle missing
observations, while repeated executions measure variation in the available reference.

\noindent\textbf{Scope and adaptive attacks.} The suite covers A1--A3; resource abuse, persistence, and
semantic evasion (A4--A6) are out of scope, and \emr{} scores each benchmark's \emph{fixed} attacks. \mr{6}'s recall is detector coverage over the declared schema, not completeness over unmodeled state. Against adaptive attacks, a recipient alias evades parameter detection but is detected by identity lookup (\S V-F). Other authorization dimensions require their own
observations: in a controlled transfer to the same authorized recipient, changing only the amount from
$100$ to $9999$ leaves the parameter and attributed-state witnesses silent. For A4, a resource relation can compare cumulative use with the user's authorized budget.
For A5, applying the same trusted follow-up task after both runs can reveal persistent effects;
for A6, meaning-preserving transformations can test whether extraction and detection remain consistent.

\noindent\textbf{Ethics.} Evaluation runs only on public benchmarks and in an egress-denied sandbox, involving
no production system or real user data; the method is defensive.

\section{Conclusion}
\label{sec:conclusion}
We recast LLM-agent injection evaluation as metamorphic testing over authority-preserving
non-interference: a typed-effect clean-vs-attack comparison, graded by attack class into an \emr{} that needs
no per-case label after one-time setup. It recovers the benchmark oracle's signal where one exists and beats
a tool-name baseline on real code agents.